\documentclass[aps,prl,reprint,superscriptaddress,amsmath,amssymb,longbibliography,nofootinbib,floatfix,nobalancelastpage]{revtex4-1}
\usepackage[T1]{fontenc}
\usepackage{lmodern,mathtools,booktabs,graphicx,microtype,xcolor}
\usepackage[colorlinks=true,linkcolor=blue!45!black,citecolor=blue!45!black,urlcolor=blue!45!black]{hyperref}
\usepackage{amsthm,array}

\theoremstyle{remark}

\newcommand{\dd}{ d}
\newcommand{\eq}[1]{Eq.~(\ref{#1})}
\newcommand{\av}[1]{\left\langle #1\right\rangle}

\graphicspath{{figures/}}

\definecolor{purp}{RGB}{120,40,170}

\begin{document}
\title{Linear Mass Trajectory from Positivity}
\author{Justin Berman}
\affiliation{Princeton Center for Theoretical Science, Princeton University, Princeton, NJ 08544, USA}
\author{Francesco Riva}
\affiliation{Department of Theoretical Physics, University of Geneva, Geneva, Switzerland}
\date{\today}
\begin{abstract}
We derive novel constraints on the spectrum of states exchanged in tree-level planar amplitudes, by studying dispersion relations in the limit of infinitely many subtractions. Positivity, crossing, and polynomial boundedness imply  that the leading Regge trajectory at any spin is at most linear in mass. Asymptotically this bound becomes more stringent: masses-squared can grow at most as spin to the $\sqrt{2}\log(1+\sqrt2)\sim1.25$. 
For allowed spectra, our approach equally constraints the couplings to these states to near-optimal values.

\end{abstract}
\maketitle
\flushbottom

\section{Introduction}

The understanding of the spectrum of fundamental particles is one of the most beautiful and most successful chapters in high energy physics.
From the classification of irreducible representations of the Poincar\'e group, to Weinberg soft theorems~\cite{Weinberg:1965nx}, relativity and quantum mechanics conspire to 
limit the set of  consistent options to describe long-distance phenomena.

In this success story, massive higher-spin states are the exception, as much less is known about their properties. Arguments based on causality and unitarity force the cutoff of any isolated higher spin theory to be parametrically close to the state's mass~\cite{Bellazzini:2023nqj,Porrati:2008rm,Porrati:2008ha,Bellazzini:2017fep,Mirbabayi:2026saz,Bertucci:2026osd,Bellazzini:2019bzh,Afkhami-Jeddi:2018apj,Bonifacio:2018aon,Berman:2024kdh,Berman:2024owc,Bellazzini:2025shd}. The presence of one such state requires a tower involving all of them. Theories involving infinitely many types of particles are hard to describe, even at weak coupling: string theory is the only known consistent construction.

The impossibility of a Lagrangian approach leads inevitably to study these theories from an amplitude point of view, and ask what amplitudes involving the exchange of infinitely many (infinitely narrow) higher-spin resonances can originate from a consistent theory~\cite{Gross:1969db,Coon:1969yw,Figueroa:2022onw,Cheung:2022mkw,Geiser:2022exp,Cheung:2023uwn,Eckner:2024pqt}. In this sense, is string theory unique?

In this article, we make progress in this direction by studying  4-point tree-level planar amplitudes  $A(s,t)=A(t,s)$, whose poles and residues determine the theory spectrum and couplings; our primary goal is to find constraints on the former independently of the latter. 
Without exchange of massless states, at low energy the amplitude can be expanded as, 
\begin{equation}
\begin{split}
A(s,t) &= \sum_{0\leq q\leq k} a_{k,q}s^{k-q}t^q\,,
\end{split}
\end{equation}
where each coefficient $a_{k,q}$ can be related by a \textit{dispersion relation} to a sum   involving the full amplitude spectrum. Causality  makes these sums convergent for  $k-q \geq N$, with $N\leq 2$ determining the amplitude large-energy behaviour $\lim_{|s|\to\infty}{A(s,t)}/{s^{N}} \to 0$. Unitarity identifies the coefficients with moments of a positive distribution subject to the crossing symmetry  condition $a_{k,q} = a_{k,k-q}$,~\cite{Bellazzini:2020cot,Arkani-Hamed:2020blm,Tolley:2020gtv,Caron-Huot:2020cmc}. 

The space of allowed coefficients is in one-to-one correspondence to the space of consistent spectra, and  can be explored numerically by  linear programming~\cite{Caron-Huot:2020cmc,Caron-Huot:2021rmr}. Alas, its convergence is  slow in certain cases \cite{Fernandez:2022kzi}, especially when extracting information about the underlying spectrum~\cite{Albert:2022oes,Huang:2025icl,Albert:2023seb,Berman:2024eid}.  In this context, analytic results are of particular importance. As shown in \cite{Berman:2024kdh,Berman:2024owc}, constraints in the (numerically intractable) limit,
\begin{align}\label{eq:}
\lim_{k\to\infty} a_{k,q} \quad \text{for}\quad q/k = 0\,,
\end{align}
access the spectrum directly. For $m_J$  the lightest mass at which a state of spin $\ell\ge J\geq N+2$ appears, they give,
\begin{align}\label{eq:spinJ}
m_{J-1} < m_{J} \leq m_{J-1}^2/m_{J-2}\,,
\end{align}
determining the behavior of the leading Regge trajectory.

Here, we study instead the constraints on,
\begin{align}\label{eq:finqlim}
\lim_{k\to\infty} a_{k,q} \quad \text{for}\quad q/k = \alpha\,,
\end{align}
with $0 < \alpha < 1$, and find that these allow for dramatic improvements in the constraints. First, we find a new bound  at finite spin,  linear in mass, 
\begin{align}\label{eq:concavity}
m_{J-1} < m_{J} \leq 2m_{J-1} - m_{J-2}\quad \text{for}\quad J\geq N+2\,.
\end{align}
Second, we find that in the asymptotic $J\to \infty$ regime, the bound on the growth of the leading trajectory masses improves to,
\begin{align}\label{eq:asb}
m_J^2\le C\,J^{\nu}\,
\end{align}
for $C$ a constant and $\nu = \sqrt{2}\log(1+\sqrt{2}) \approx 1.25$. This is much stronger than  $m_J \lesssim J$, as implied by \eq{eq:concavity}, and it almost reaches the slope of string theory trajectories, linear in mass-squared.

Finally, we extend these constraints on the spectrum into bounds on the actual couplings to the states on the leading Regge trajectory. 
We show an efficient way of bounding  the maximally allowed couplings, by resumming infinitely many constraints from crossing symmetry.
Comparing these analytic constraints  with standard numerical implementations in this context \cite{Albert:2022oes,Albert:2023seb,Berman:2024wyt,Albert:2024yap,Huang:2025icl}, we  find simple analytic bounds that beat the standard numerical method. We also explain how to improve the resummed  constraint numerically and show it is optimal in the limit that $m_{J}\to m_{J-1}$. Taken together our results provide sharp, analytically controlled boundaries for tree-level amplitudes.

\section{Positive Relations}
\label{sec:DR}
Consider  a planar  amplitude $A(s,t)=A(t,s)$, with massless external
scalars in 4 dimensions. We take the amplitude to be meromorphic, assume no pole associated with massless particle exchange,  and polynomial residues of
finite degree at each isolated pole.
For simplicity of presentation, we assume an unsubtracted dispersion relation ({we generalize this to a different number of subtractions in Appendix~\ref{sec:subtractions}}),
\begin{align}
 A(s,t)&=\frac1\pi\int_{\mu_0}^{\infty}
 \frac{\operatorname{Im}A(\mu,t)}{\mu-s}\,\dd\mu\nonumber\\
 &=\sum_{\ell\ge0}\int_{\mu_0}^{\infty}
 \frac{P_\ell(1+2t/\mu)}{\mu-s}\,\dd\rho_\ell(\mu)\,,
 \label{eq:unsubtracted-dispersion}
\end{align}
with $\dd\rho_\ell\ge0$ from unitarity -- a pole  associated with the exchange of a particle of spin $J$ contributes
$
 \left.\dd\rho_\ell(\mu)\right|_{\mathrm{pole}}
 =\lambda_J\delta_{\ell J}\delta(\mu-\mu_J)\,\dd\mu
 $, with coupling $\lambda_J>0$.

Expanding   both sides around $t\approx 0$  gives~\cite{Arkani-Hamed:2020blm},
\begin{align}
A(s,t)&=\sum_{k\ge0}\sum_{q=0}^k a_{k,q}s^{k-q}t^q,\qquad
 a_{k,q}&=\av{\mu^{-k-1}v_{\ell,q}}.\label{eq:moments}
\end{align}
Here $\av f=\sum_\ell\int f(\mu,\ell)\,\dd\rho_\ell(\mu)$, and
\begin{align}
 v_{\ell,q}&=\frac1{(q!)^2}
 \prod_{i=0}^{q-1}\big[\ell(\ell+1)-i(i+1)\big]\nonumber\\
 &=\begin{cases}
 \displaystyle\frac{(\ell+q)!}{(\ell-q)!(q!)^2},&\ell\ge q,\\
 0,&\ell<q.
 \end{cases}
 \label{eq:angular-product}
\end{align}
The $v_{\ell,q}$ are the Taylor coefficients of Legendre polynomials 
$P_\ell(1+2x)=\sum_qv_{\ell,q}x^q$, they are positive for $q\le\ell$, and
they vanish for $q>\ell$ because $P_\ell$ has degree $\ell$. Understanding these coefficients and their asymptotic behaviours is a central element of this article: we illustrate them in Fig.~\ref{fig:v}.
{In particular, we will use dispersion relations at large numbers of subtractions where, using Stirling's formula at large
 $\ell, q$,
\begin{equation}
 \begin{gathered}
 v_{\ell,q}=e^{\,q\,\varphi(\ell/q)+O(\log\ell)},\\
 \varphi(x)=(1+x)\log(1+x)+(1-x)\log{|1-x|},
 \end{gathered}
 \label{eq:v-exp}
\end{equation}
for $x=\ell/q\ge1$. As illustrated in the image, this limit is approached from below;  this implies an overall $q$-independent bound,
\begin{equation}
v_{\ell,q}\le(1+\sqrt2)^{2\ell}
\label{eq:bounoverall}
\end{equation}
extracted from the maximum of \eq{eq:v-exp} ({red dotted} in the figure).
Instead, at fixed $q$ and large $\ell$,  \eq{eq:angular-product} implies the more refined,
\begin{equation}
v_{\ell,k}\le\frac{[\ell(\ell+1)]^k}{k!^2}\label{eq:fixbond}
\end{equation}
shown {dash-dotted} in Fig.~\ref{fig:v}.
\vspace{5mm}

\begin{figure}[ht]
\centering
\includegraphics[width=\linewidth]{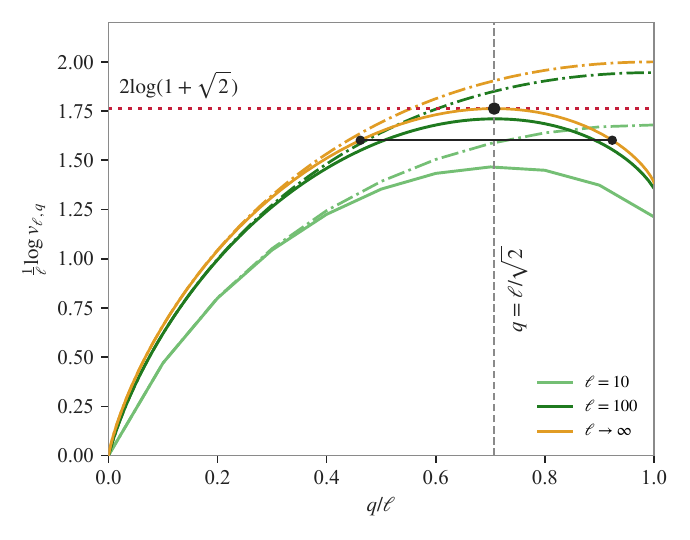}
\caption{{The  coefficients $\frac1\ell\log v_{\ell,q}$ against $1/x=q/\ell$, for $\ell=10,100$
(green). As $\ell\to\infty$ they approach $\varphi(x)/x$
of~\eq{eq:v-exp} (solid orange) from below. Each curve peaks at
$q\simeq\ell/\sqrt2$, and stays below the global maximum $2\log(1+\sqrt2)$ (red dotted).
At small $1/x$, instead, $v_{\ell,q}$ is closer to the bound
\eq{eq:fixbond} (dash-dotted), which grows like $\ell^{2q}$ and is
weaker near the peak. {Null constraints, \eq{eq:crossing}, compare a state $\ell$ at the two points $q/\ell$ and $(k-q)/\ell$ (black segment for $k=3q$ and black dot for $k=2q+1$).}}}
\label{fig:v}
\end{figure}

For fixed $q$, the $a_{k,q}$ are moments of a positive measure and satisfy  inequalities implying monotonicity and convexity~\cite{Bellazzini:2020cot,Chiang:2021ziz,Bellazzini:2021oaj}.
Here we are not interested in the totality of bounds that emerge from dispersion relations, as already studied in many works, but we are interested in designing \emph{efficient  combinations} that carry information about the spectrum. 
The most versatile approach to these constraints are H\"older inequalities,  that follow from positivity of the measure.
 For functions $f_i$ satisfying,
 \begin{equation}
f_0\le C\,f_1^{\theta_1}\cdots f_n^{\theta_n}\,\,\,\forall (\mu,\ell)\Rightarrow \av{f_0}\le C\,\av{f_1}^{\theta_1}\cdots\av{f_n}^{\theta_n},
 \label{eq:holder-sum}
\end{equation}
with  $C$ constant, and $\theta_i>0$
 with $\sum_i\theta_i=1$. 
The  special case {$f_0=v_{\ell,q}/\mu^{k+1}$, $f_{1}=v_{\ell,q}/\mu^{k}$, $f_{2}=v_{\ell,q}/\mu^{k+2}$} leads to  Cauchy-Schwarz inequality, 
\begin{equation}
 a_{k,q}^2\le a_{k-1,q}\,a_{k+1,q}.
  \label{eq:moment-ineqs1}
\end{equation}
Similarly,  if we call  $\mu_J=m^2_J$ the \emph{first} physical mass-squared where spin $\ell\ge J$ appears, so that every state of spin $\ell\ge J$ has $\mu\ge\mu_J$, then the measure in $a_{k,q}$ has support only on states with spin $\ell\geq q$ (see \eq{eq:angular-product}). We can then chose $C=1/\mu_q$, {$f_0=v_{\ell,q}/\mu^{k+1}$} %
 and $f_1=v_{\ell,q}/\mu^k$ to obtain the monotonicity of moments,
\begin{equation}
 \mu_q\,a_{k,q}\le a_{k-1,q}.
 \label{eq:moment-ineqs2}
\end{equation}
As we discuss below, it is also possible to find relations  between functions with different $q_i$, $f_i\propto v_{\ell,q_i}$: if they are satisfied on individual $(\mu,\ell)$ then \eq{eq:holder-sum} guarantees they are satisfied by the $a_{k,q}$. Such relations will be responsible for our new results.

All these bounds hold for any positive measure and hence also for any spectrum.
The  non-trivial ingredient that will end up shaping the spectrum is crossing symmetry, which implies the null constraint \cite{Caron-Huot:2020cmc,Tolley:2020gtv},
\begin{equation}
a_{k,k-q}- a_{k,q}=0\label{eq:crossing}\,.
\end{equation}
Here, the first term  involves only states with spin $\ell\geq k-q$, while the second has only $\ell\geq q$, so that for {$k>2q$} %
 the integrand $(v_{\ell,k-q}-v_{\ell,q})/\mu^{k+1}$ is negative  on the spins
$q\le\ell<k-q$ and  positive at large $\ell$. So the lower spins must be compensated by higher
ones, suppressed by their heavy mass and enhanced only by the $v_{\ell,q}$. How much the $v_{\ell,q}$ can make up for is what limits the growth
of the masses with spin -- hence the importance of understanding the asymptotic behaviour of these coefficients.

\section{Lightest Resonances}
\label{sec:vector}

In this section, we focus on the three lowest-spin  particles in the spectrum, with spin~$J=0,1,2$. Our goal is to derive, analytically, the most stringent bound on these masses, independently of their couplings.
From \cite{Berman:2024kdh} we have that $0<\mu_0<\mu_1<\mu_2$ and that all states have $\mu\ge\mu_0$, with all spins
$\ell\ge2$ further confined to~$\mu\ge\mu_2$. Additional poles (or positive spectral density)
are allowed, subject to these thresholds. 

Crossing \eq{eq:crossing} gives $a_{k,1}=a_{k,k-1}$, $a_{k-1,0}=a_{k-1,k-1}$
and $a_{k+1,2}=a_{k+1,k-1}$, so all three coefficients involve
the same  factor $v_{\ell,k-1}$. Then
\eq{eq:moment-ineqs1}, with $q=k-1$,  gives,
\begin{equation}
 a_{k,1}^2\le a_{k-1,0}a_{k+1,2}\,,
 \label{eq:unshifted}
\end{equation}
where the importance of this expression lies in the fact that  $a_{k+1,2}$ has contributions only from $J\geq 2$ and  $a_{k,1}$ has no contribution from the scalar.

Meanwhile,
calling $\bar\lambda_J\equiv\frac{\lambda_J}{\mu_J a_{0,0}}$ the normalised coupling of the spin-$J$ state, 
\eq{eq:moment-ineqs2} implies,
\begin{align}
 a_{k,1}&\ge2\bar\lambda_1 \frac{a_{0,0}}{\mu_1^{k}},\nonumber\\
 a_{k,0}&\le \frac{a_{0,0}}{\mu_0^{k}}, \label{eq:threshold-bounds}\\
 a_{k,2}&\le\frac{a_{2,2}}{\mu_2^{(k-2)}}
 \le \frac{a_{0,0}}{\mu_0^{2}\mu_2^{(k-2)}}\quad(k\ge2).\nonumber
\end{align}
Here the strategy for choosing inequalities is that we want them to be in the direction such that they can be readily used in \eq{eq:unshifted}; to obtain them, we bound $a_{k,q}$ from below with  the contribution of a single massive particle exchange (as in the first case of  \eq{eq:threshold-bounds}), and from above with powers of the masses $\mu\ge\mu_q$, as in the second and third cases.

We then obtain
\begin{equation}
\bar\lambda_1\le\frac{1}{2}\sqrt{\frac{\mu_2}{\mu_0}}\left(\frac{\mu_1^2}{\mu_0\mu_2}\right)^{\frac{k}{2}}.
 \label{eq:old-vector}
\end{equation}
In the $k\to \infty$ limit, the spin-1 coupling can remain non-zero only if
$m_1^2\ge{m_0m_2}$, which is the limit obtained in~\cite{Berman:2024kdh}. If this limit is not respected, the spin-1 decouples, and similar arguments can be used to show that all other exchanged states decouple as well.

The bounds stems from a simple series of ingredients: a H\"older inequality,  crossing symmetry, then  upper (from $\mu_J$) and lower (from one of the resonances at $\mu_{0,1,2}$%
) bounds on the $a_{k,q}$; the $k\to \infty$ then isolates the allowed mass relation.

\vspace{5mm}

A stronger bound on $\mu_1$ (and on the spectrum in general) would arise if we find a relation that involves more powers of $\mu_2$ than $\mu_0$, since $\mu_2>\mu_0$. For this we need a convex relation
of the form of \eq{eq:unshifted}, but with something like $a_{k-1,0}a_{k+1,2}\to a_{k-h,0}a_{k+h,2}$ on the RHS, which by crossing is equivalent to,
\begin{equation}
 a_{k,k-1}\le K\sqrt{a_{k-h,k-h}\,a_{k+h,k+h-2}},
 \label{eq:want}
\end{equation}
with $K$ a constant and $h>1$. This relation does not immediately appear among the ones mentioned in Section~\ref{sec:DR}, and it is easy to see why: it is already violated for a spectrum made of a single state at mass $\mu$ and spin $\ell$,\footnote{This spectrum  violates crossing, but we use it here because it represents the input of H\"older inequalities: if an inequality is satisfied for all spectra with a single state, then it is satisfied for all spectra, see \eq{eq:holder-sum}.} where
powers of $\mu$  cancel and \eq{eq:want} is left with,
\begin{equation}
 v_{\ell,k-1}\not\leq K\sqrt{v_{\ell,k-h}\,v_{\ell,k+h-2}}\,\quad k-1\le\ell<k+h-2\,,
 \label{eq:one-state}
\end{equation}
so we cannot use \eq{eq:holder-sum} to promote it to \eq{eq:want}.
For $h=1$ it works  with
$K=1$ (it is the crossing version of Cauchy-Schwartz), but for $h>1$  it fails at the lowest spins where~$v_{\ell,k+h-2}=0$. This is illustrated by the  white dots in Fig.~\ref{fig:NC}, which diverge for small spin. At large $\ell$, instead, since $v_{\ell,q}\lesssim \ell^{2q}$ in \eq{eq:fixbond}, both sides of the equations grow as $\sim \ell^{2(k-1)}$, and the inequality can be satisfied.}

\begin{figure}[t]
\centering
\includegraphics[width=\linewidth]{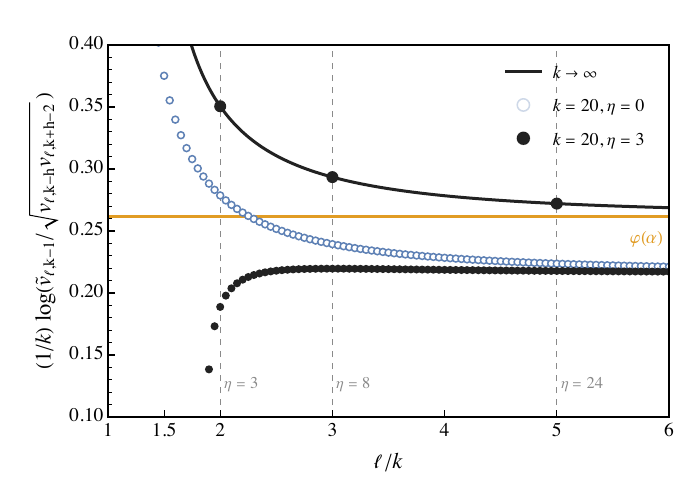}
\caption{{\eq{eq:one-state}  as a ratio, for
$h=k/2$ ($\alpha=1/2$) as a function of
$x=\ell/k$. Without the null constraint ($\eta=0$; white dots) 
spins with $x<1+\alpha$ have  $v_{\ell,k+h-2}=0$ and diverge, and the inequality can't be satisfied for any $K$. With null constraint (black dots), the ratio is lowered and  spins with {$x\lesssim\sqrt{1+\eta}$} %
 are dropped (dashed lines for $\eta=3,8,24$).
 As $k\to\infty$ (black
line, $g(\alpha,x)$ of~\eqref{eq:g-shift}),  it decreases to $\varphi(\alpha)$ (orange) as $\eta$ grows and sends $x\to \infty$.}}
\label{fig:NC}
\end{figure}

\begin{figure}[t]
\centering
\includegraphics[width=\linewidth]{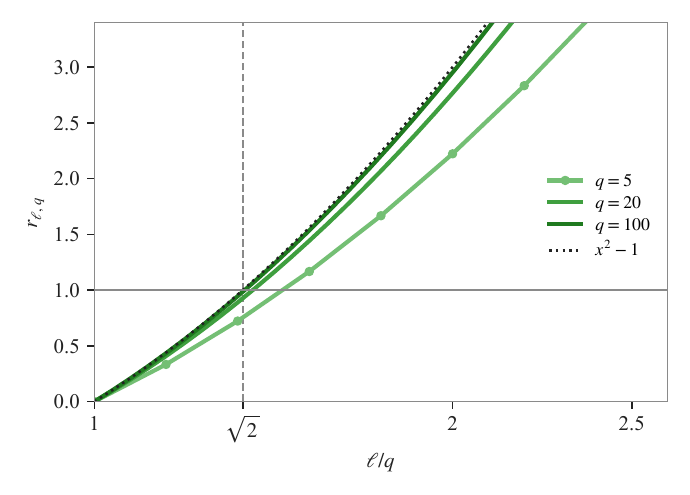}
\caption{{%
The ratio
$r_{\ell,q}=v_{\ell,q+1}/v_{\ell,q}$  of~\eqref{eq:ratio}}
as function of spin $x=\ell/q$. For $q\to\infty$ it tends to $x^2-1$ 
(dotted) and is always below it at
finite $q$. It crosses $1$
at $\ell\simeq\sqrt2q$ {(vertical dashed)}.}
\label{fig:ratio}
\end{figure}

There is a way to remove the problematic spins without changing the inequality \eq{eq:want}: we can add to the LHS a null constraint  \eq{eq:crossing} \cite{Caron-Huot:2020cmc,Tolley:2020gtv},
\begin{equation}
 0= a_{k-q}-a_{k,q}=\left\langle\frac{ v_{\ell,k-q}-v_{\ell,q}}{\mu^{k+1}}\right\rangle 
\end{equation}
 with a coefficient $\eta$. This leaves the average untouched but modifies the integrand; we can then chose $\eta$ large enough that the inequality \eq{eq:one-state} is satisfied for all~$\ell$.
 We choose $q=2$, but any $q\geq 2$ would do  ($q=0,1$ instead would not help towards obtaining a better bound) and write the LHS of \eq{eq:want} as
 \begin{equation}
 a_{k,1}=\av{\frac{v_{\ell,1}-\eta(v_{\ell,k-2}-v_{\ell,2})}{\mu^{k+1}}}=\av{\frac{\tilde v_{\ell,k-1}}{\mu^{k+1}}}+\eta\,a_{k,2},
 \label{eq:NC-shift}
\end{equation}
with 
\begin{equation}
\tilde v_{\ell,k-1}\equiv v_{\ell,k-1}\Big(1-\eta\,\underbrace{\frac{v_{\ell,k-2}}{v_{\ell,k-1}}}_{1/r_{\ell,k-2}}\Big)\,,
\label{eq:vtilde}
\end{equation}
where we used crossing to write it in this compact form and defined
the ratio,
\begin{equation}\label{eq:ratio}
 r_{\ell,q}\equiv\frac{v_{\ell,q+1}}{v_{\ell,q}}=\frac{(\ell-q)(\ell+q+1)}{(q+1)^2}.
\end{equation}
This ratio increases monotonically in  $\ell$ at fixed $q$, as we illustrate in Fig.~\ref{fig:ratio}, and for large $q$ it asymptotes from below to $x^2-1$, with $\ell=x q$.
Therefore $\tilde v_{\ell,k-1}\le0$ on the lowest spins where  \eq{eq:vtilde} has $r_{\ell,k-2}\le\eta$. These spins contribute negatively to $a_{k,1}$, and
leaving them out can only increase the sum. If this is satisfied at $\ell=k+h-3$, they include all the spins that failed \eq{eq:one-state}. On
the other spins, instead, $0<\tilde v_{\ell,k-1}<v_{\ell,k-1}$ and we have,
\begin{equation}
 a_{k,1}\le\eta\,a_{k,2}+K_\eta\sqrt{a_{k-h,0}\,a_{k+h,2}}\,.
 \label{eq:shift}
\end{equation}
with 
\begin{equation}
 K_\eta=\max_{\tilde v>0}\frac{\tilde v_{\ell,k-1}}{\sqrt{v_{\ell,k-h}v_{\ell,k+h-2}}}.
 \label{eq:randK}
\end{equation}
Without the null
constraint, the ratio $v_{\ell,k-1}/\sqrt{v_{\ell,k-h}v_{\ell,k+h-2}}$ is
infinite at the lowest spins, then it decreases  monotonically with $\ell$. 
With  $\eta\neq 0$, the $\max_{\tilde v>0}$ is saturated by the smallest spins with $\tilde v>0$, which is controlled by $\eta$: the larger $\eta$, the more spins
it removes, and the smaller~$K_\eta$ becomes -- this, in turn, means a stronger bound.

Now, combining \eq{eq:shift} with \eqref{eq:threshold-bounds} yields,
\begin{equation}
 \bar\lambda_1\le \frac{1}{2}\left(\frac{\mu_2}{\mu_0}\right)^{2}\left[\eta\left(\frac{\mu_1}{\mu_2}\right)^{k}
+K_\eta\left(\frac{\mu_0}{\mu_2}\right)^{\frac{h+2}{2}}\left(\frac{\mu_1^2}{\mu_0\mu_2}\right)^{\frac{k}{2}}\right].
 \label{eq:finite-vector}
\end{equation}
For $h=1$ and $\eta=0$ this  is  \eq{eq:old-vector}; in fact any constant $h$ leads to \eq{eq:old-vector} as we take $k\to \infty$.
Instead, a stronger bound emerges if we take a growing $h=\lfloor\alpha k\rfloor$, with $0<\alpha<1$ ($\alpha\geq1$ would lead to $h\geq k$ which is incompatible with our use of $h$ in \eq{eq:randK}).

\begin{figure}[htbp]
 \centering\includegraphics[width=\linewidth]{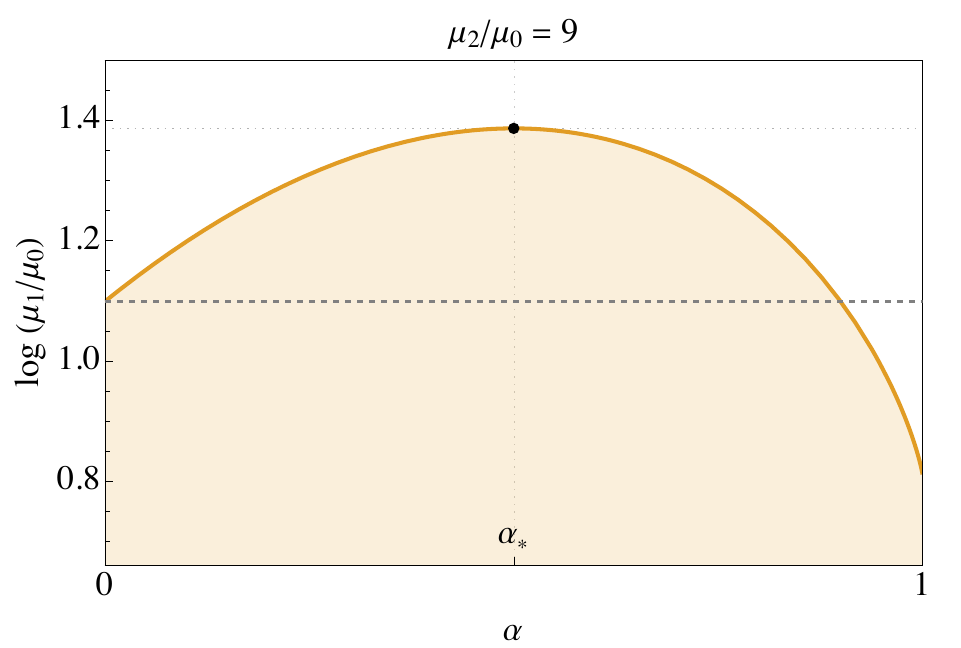}
 \caption{The lower bound $B(\alpha)$ on $\log \mu_1/\mu_0$, for
 $\mu_2/\mu_0=9$, see \eq{eq:log-bound}. The maximum occurs at $\alpha_*=1/2$ and
 gives $\mu_1/\mu_0\ge4$. The horizontal dashed line is the geometric-mean
 bound $\mu_1/\mu_0\ge3$ %
 from \cite{Berman:2024kdh}.}
 \label{fig:alpha}
\end{figure}

Now we can study the large $k$ limit of \eq{eq:finite-vector} as a function of $\eta$ and $\alpha$ and see where the best bound comes from.
The first term in \eq{eq:finite-vector} decays exponentially in $k$ for
$\mu_1/\mu_2<1$, which is always satisfied~\cite{Berman:2024kdh}, as long as $\eta$ is subexponential $\eta^{1/k}\to1$.
The second term is minimised by large $\eta$, that forces the max in \eq{eq:randK} to be evaluated at large spin (the vertical dashed lines in Fig.~\ref{fig:NC}). For $\eta=k$ (any other power-growth will equally do) at large $k$ only spins $\ell\gtrsim\sqrt\eta\,k=k^{3/2}$ survive, as can be read from the asymptotic form of $r_{\ell,q}$ below \eq{eq:ratio}. Then  we can study $K_\eta$ using  Stirling's formula \eq{eq:v-exp} at $k\to\infty$, $\ell=xk$, and then $x\to\infty$,\footnote{
More precisely, at $k\to\infty$
\begin{equation}
\frac{v_{\ell,k-1}}{\sqrt{v_{\ell,k-h}v_{\ell,k+h-2}}}\xrightarrow[k\to\infty]{}
e^{k g(\alpha,x)}
\end{equation}
with 
\begin{equation}
 g(\alpha,x)=\varphi(x)-\tfrac12\Big[(1-\alpha)\,\varphi\Big(\frac{x}{1-\alpha}\Big)
 +(1+\alpha)\,\varphi\Big(\frac{x}{1+\alpha}\Big)\Big]
 \label{eq:g-shift}
\end{equation}
which is shown by the black line in Fig.~\ref{fig:NC}. This decreases as we go to higher spin, i.e. larger $x$. So, by choosing $\eta$ larger and larger, we can force the  $\max_{\tilde v>0}$ in \eq{eq:randK} to be evaluated on larger and larger spins for which $\tilde v$ is positive, approaching \eq{eq:Kfinal} (vertical thresholds dashed in Fig.~\ref{fig:NC}).
}
\begin{equation}
 \lim_{k\to\infty}{K_\eta^{1/k}}=e^{\varphi(\alpha)}\,.
 \label{eq:Kfinal}
\end{equation}
As we illustrate in Fig.~\ref{fig:NC}, a fixed $\eta$ would lead  $K_\eta$ to be evaluated on the black line, where it is always larger than this asymptotic value.
So we find that as $k\to \infty$, the coupling $\bar\lambda_1$ is suppressed by,
\begin{equation}
\bar\lambda_1\leq \left(e^{{\varphi}(\alpha)}\frac{\mu_1}{\mu_0^{(1-\alpha)/2}\,\mu_2^{(1+\alpha)/2}}\right)^k\,.
\end{equation}
Now we can chose the coefficient $\alpha$  arbitrarily to obtain the most  stringent bound.
To see how, we fix $\mu_0$ and $\mu_2$ and ask what is the strongest bound on~$\mu_1/\mu_0$,
\begin{equation}
 \log \frac{\mu_1}{\mu_0}\ge
 \frac{1+\alpha}{2}\log\frac{\mu_2}{\mu_0}-\varphi(\alpha)\equiv B(\alpha).
 \label{eq:log-bound}
\end{equation}
which we show in Fig.~\ref{fig:alpha} as a function of $\alpha$. The maximum occurs at
\begin{equation}
 \begin{gathered}
 \alpha_* =\frac{\sqrt{\mu_2}-\sqrt{\mu_0}}{\sqrt{\mu_2}+\sqrt{\mu_0}}\, \qquad
 B(\alpha_*)=2\log\frac{\sqrt{\mu_0}+\sqrt{\mu_2}}{2\sqrt{\mu_0}}.
 \end{gathered}
 \label{eq:alpha-star}
\end{equation}
and we obtain, in terms of the masses $m_J=\sqrt{\mu_J}$,
\begin{equation}\label{eq:linearbndm2}
m_0+m_2\le2m_1\,.
\end{equation}
A \emph{linear} bound on the masses (but quadratic on the squared masses).

These arguments can be generalised to dispersion relations with at least $N$ subtractions and any three consecutive spins $J-2,J-1,J$ and obtain \eq{eq:concavity}.
We report the details in  Appendix \ref{sec:subtractions}.

\section{An Asymptotic Bound on the Trajectory Exponent}
\label{sec:trajectory}

In this section we show it is not possible to saturate the bound \eq{eq:concavity} at \emph{all} poles and present a stronger bound on the asymptotic slope of the leading  trajectory.  

As an appetizer, we look at the specific spectrum that saturates it,
\begin{equation}
m_J=m_0+J(m_1-m_0),\quad J=0,1,2,\ldots .
 \label{eq:linear-spectrum}
\end{equation}
so that every spin-$\ell$ state has mass at least $m_\ell$ -- we work here on the zero subtractions scenario, though this assumption can  can be easily relaxed.
We use the
crossing relations $a_{k,0}=a_{k,k}$.  On the LHS the scalar pole gives 
$a_{k,0}\ge\lambda_0\mu_0^{-k-1}$. On the RHS, instead, $a_{k,k}$ has contributions from spins $\ell\ge k$  only, and these have masses above the leading trajectory $\mu\ge\mu_\ell\sim \ell^2$, \eq{eq:linear-spectrum}. Meanwhile $a_{k,k}$ also contains
$v_{\ell,k}\le[\ell(\ell+1)]^k/(k!)^2$, \eq{eq:fixbond}. So, in $a_{k,k}$ we have $v_{\ell,k}$ suppressed by $\mu_\ell^{k}$ and both grow like~$\ell^{2k}$, creating a tension,
\begin{equation}
\frac{\lambda_0}{\mu_0^{k+1}}\leq a_{k,0}=a_{k,k}\le \frac{a_{0,0}}{k!^2}\left(\frac{\mathcal B}{\mu_0}\right)^k,
\label{eq:boundB}
\end{equation}
where
$\mathcal B\equiv\sup_{\ell\ge1}\mu_0\,\ell(\ell+1)/\mu_\ell$ is finite  on the
linear-in-mass trajectory in \eq{eq:linear-spectrum}.\footnote{We have that $\mathcal B= m_0^2/(m_1-m_0)^2$ for $m_0<m_1\leq3m_0$ and $\mathcal B\approx m_0/(4m_1-8m_0))$ for $m_1\gtrsim 3m_0$; for larger $m_1$ one has to take into account that the maximum falls onto a discrete $\ell$.} Hence
\begin{equation}
\bar\lambda_0= \frac{\lambda_0}{\mu_0\,a_{0,0}}\le\frac{\mathcal B^k}{k!^2} \xrightarrow[k\to\infty]{}0\,.
\end{equation}
and the spin-0 state decouples. If scalars decouple in a theory with unsubtracted dispersion relations, then the whole tower must decouple as well, so this trajectory is excluded. 
\vspace{5mm}

This asymptotic bound implies that  $\liminf_{J\to\infty} m_J^2/J^2=0$.
In fact, we now prove a much stronger asymptotic bound:
\begin{equation}
m_J^2\le C\,J^{\nu}\,,\quad  \nu\equiv\sqrt2\log(1+\sqrt2)\,, \quad C\equiv e^{\nu}\sqrt{\frac{a_{1,1}}{a_{3,2}}}\,.\label{eq:megabound202}
    \end{equation}
To get this,
instead of starting with $a_{k,0}=a_{k,k}$, we need  a relation that involves more powers of the mass, and  fewer powers of $\ell$ from the $v_{\ell,q}$, so that we can exclude also slower-growing trajectories. So, in the general family of null constraints $a_{k,q}=a_{k,k-q}$, we want to maximise~$k$ and minimise~$k-q$, subject to $k>2q$, which leads to $k=2q+1$: our starting point is,
\begin{equation}\label{eq:central}
 a_{2q+1,q+1}=a_{2q+1,q}\,.
\end{equation}
As in the appetizer above, we search for an upper bound on the RHS, in terms of $\mu_q$, a high-spin mass, and a lower bound on the LHS, in terms of  lower spin quantities. 
\vspace{5mm}

\emph{Upper bound.} %
Monotonicity \eq{eq:moment-ineqs2} implies that {$a_{2q+1,q}\leq \langle v_{\ell,q}/\mu\rangle/\mu_q^{2q+1}$}. However  $v_{\ell,q}$ grows like $\ell^{2q}$ on the individual $\ell$ states, so that {$\langle v_{\ell,q}/\mu\rangle$} can be arbitrarily large. This is analogous to what we found in the first section, \eq{eq:NC-shift}, and we solved by adding a null constraint that tames the unwanted bad behaviour. We repeat this here,
\[
 a_{2q+1,q}=(1+\eta)\,a_{2q+1,q}-\eta\,a_{2q+1,q+1}=\av{\frac{\hat v_{\ell,q}}{\mu^{2q+2}}},
\]
with
\begin{equation}
\hat v_{\ell,q}\equiv v_{\ell,q}\big[1+\eta\,(1-r_{\ell,q})\big]
\label{eqvhat}
\end{equation}
Recall from Fig.~\ref{fig:ratio} that
$r_{\ell,q}$ grows with $\ell$ and equals $1$ at $\ell\simeq\sqrt2q$. Therefore,
\begin{itemize}
\item $\ell<\sqrt2q$ are enhanced, by at most a factor $1+\eta$,
  reached at $\ell=q$, where $r_{q,q}=0$;
\item $\ell=\sqrt2q$ is unchanged, whatever $\eta$;
\item  $\ell>\sqrt2q$ are reduced, and the highest ones, those with
  $r_{\ell,q}\ge(1+\eta)/\eta$, get $\hat v\le0$.
\end{itemize}
States with $\hat v\le0$ can be dropped if we are searching for an upper bound: choosing $\eta=1/(r_{L(\eta),q}-1)>0$ means that these are the states with $\ell\ge L(\eta)\gtrsim\sqrt{2}q$, see \eq{eqvhat}. So now we have a limited domain to evaluate $\langle v_{\ell,q}\rangle$, and we can find an upper bound. 

On the states that are kept, we have (see first bullet)
$\hat v_{\ell,q}\le(1+\eta)\,v_{\ell,q}$. In turn, since now $\ell\leq L(\eta)-1$, \eq{eq:bounoverall}  is an upper bound on $v_{\ell,q}$ and leads to,
\begin{equation}\label{eq:lowerb}
{a_{2q+1,q} \le\frac{(1+\eta)\,(1+\sqrt2)^{2(L(\eta)-1)}}{q(q+1)}\,\frac{a_{1,1}}{\mu_q^{2q}},}
\end{equation}
{where we used $\mu\ge\mu_q$ and $v_{\ell,1}=\ell(\ell+1)\ge q(q+1)$ on the states with $\ell\ge q$.}
This can in principle be optimised for~$\eta$, 
but for the simple choice $L=\lceil\sqrt2q\rceil+1$ the factor $(1+\eta)/q(q+1)\leq 1$ and we obtain, 
 \begin{equation}
{a_{2q+1,q}\le e^{2\nu q}\,\frac{a_{1,1}}{\mu_q^{2q}}}\label{eq:uppers}
\end{equation}
 with $\nu$ defined in \eq{eq:megabound202} -- this is already sufficient for our purpose.

\vspace{5mm}
\emph{Lower bound.} Now we need to show that
$a_{2q+1,q+1}$ has a lower bound  such that it cannot fall too fast in $q$. Contrary to the situation at the beginning of this section, \eq{eq:central} has asymptotically the same spin content on both sides, so we cannot bound the LHS by the lowest spins. Moreover, the monotonicity bounds of \eq{eq:moment-ineqs2} cannot provide a lower non-trivial bounds on the $a_{k,q}$'s, only upper bounds. Convexity, in the form of H\"older inequalities \eq{eq:holder-sum}, can instead bound one of the $a_{k,q}$  in terms of two or more of the lower ones. For instance, the relation,
\begin{equation}\label{eq:direct}
 a_{3,2}^{\,q} \overset{?}{\leq}  R\,a_{2q+1,q+1}\,a_{1,1}^{\,q-1},
\end{equation}
has the same powers of  mass,  and could work if it were correct.  The integrands have also the same large-$\ell$ behaviour on both sides (according to \eq{eq:fixbond}), but for $2\le\ell\le q$ we have that 
$
 v_{\ell,2}^{\,q}\not\le R\,v_{\ell,q+1}\,v_{\ell,1}^{\,q-1},
$
since the RHS vanishes and the LHS does not. The trick of adding a null constraint doesn't  work to lift the inequality for so many values of $\ell$: $a_{2q+1,q+1}-a_{2q+1,q}=0$ is the only null constraint that does not modify the large-$\ell$ behaviour,\footnote{At this order we can add to $a_{2q+1,q+1}$ in the RHS any combination $\sum_{p\le q}\eta_p\,(a_{2q+1,p}-a_{2q+1,2q+1-p})=0$, to give it support on $p\le\ell<q$ without changing its value. For $p_0$ the lowest $p$, the
state with spin $\ell=p_0$  has weight $\eta_p\,v_{p,p}$, because all the
other $v_{p_0,p'}=0$ for $p'>p_0$;  so we need $\eta_p>0$. But then at large $\ell$,
$-\eta_p\,v_{\ell,2q+1-p_0}\sim \ell^{2(2q+1-p_0)}$ has the largest growth and dominates, making the integrand negative and spoiling 
H\"older inequality. 
 Only $p=q$ avoids this, because its partner $a_{2q+1,q+1}$ is what 
we started from.}
 and it can  only modify {$\ell=q$} %
 in this expression.

The less ambitious version, 
\begin{equation}\label{eq:precD}
 a_{2q-1,q}^{\,q}\le R^{q-1}\,a_{2q+1,q+1}^{\,q-1}\,a_{1,1},
\end{equation}
instead, can be made to work using the null constraint, since {for large enough $R$ it fails only on spin $\ell=q$ where $v_{q,q+1}=0$ -- this is illustrated in Fig.~\ref{fig:D} by open dots growing as $\ell\to q$.
Adding the null constraint $a_{2q+1,q+1}-a_{2q+1,q}=0$ lowers $\ell=q$ and makes the inequality work (black dots/line in the figure).
Then, we can apply \eq{eq:precD} recursively and obtain something of the form \eq{eq:direct}. Let's see how this works, while searching for the smallest $R$ to obtain the tightest bound.

As in \eq{eq:NC-shift}, we add to  $a_{2q+1,q+1}$ a null constraint,
\begin{gather}\nonumber
 a_{2q+1,q+1}=(1-\eta)\,a_{2q+1,q+1}+\eta\,a_{2q+1,q}=\av{\frac{\tilde v_{\ell,q+1}}{\mu^{2q+2}}},\\
 \tilde v_{\ell,q+1}\equiv
v_{\ell,q+1}\left(1-\eta\Big(1-\frac1{r_{\ell,q}}\Big)\right),\label{eq:vtilde2}
\end{gather}
with $r_{\ell,q}$ from \eq{eq:ratio}. Since $r_{\ell,q}$ grows with
$\ell$ (recall Fig~\ref{fig:ratio}), we have in analogy to (but in the opposite direction than)  the previous section,
\begin{itemize}
\item $\ell< \sqrt2q$ are enhanced, and the lowest 
  $\ell=q$, gets  positive weight $\eta\,v_{q,q}$ instead of $0$;
\item $\ell=\sqrt2q$ is unchanged, whatever $\eta$;
\item  $\ell>\sqrt2q$ are reduced, by at most a factor $1-\eta$.
\end{itemize}
So the integrand of \eq{eq:precD} can satisfy the inequality at all spins if we evaluate the RHS using $\tilde v$ of \eq{eq:vtilde2}. This is visible by the $\eta\neq 0$ lines in Fig.~\ref{fig:D}.

Now we can choose the value of $\eta$ that gives the smallest $R$ in \eq{eq:precD}, corresponding in the figure to the curve with the smallest maximum. Finite $\ell,q$ curves lie below their infinite limit, where we can use \eq{eq:v-exp} to find the optimal $\eta$:
\begin{align}
\log R&=\min_\eta \max_\ell\frac{1}{q-1}\log \frac{v_{\ell,q}^q}{\tilde v_{\ell,q+1}^{q-1}v_{\ell,1}} \nonumber
\\&{\xrightarrow[q\to\infty]{}\min_\eta \max_x \log\frac{(x-1)^{-x} (x+1)^x}{\eta \left(\frac{1}{x^2-1}-1\right)+1}}\,.\label{eq:minmax}
\end{align}
It is easy to see that at $x=\sqrt 2$ this is $\eta$-independent: all the $q\to\infty$ curves of
Fig.~\ref{fig:D} pass through $(\sqrt2,2\nu)$, the black dot. This point cannot be lowered further, and there is an optimal value of $\eta$ ($\eta=\eta_*$, black line in the figure) for which it's the maximum, where \eq{eq:minmax} gives  $R=e^{2\nu}$ with~$\nu=\sqrt2\log(1+\sqrt2)$.

\begin{figure}[t]
\centering
\includegraphics[width=\linewidth]{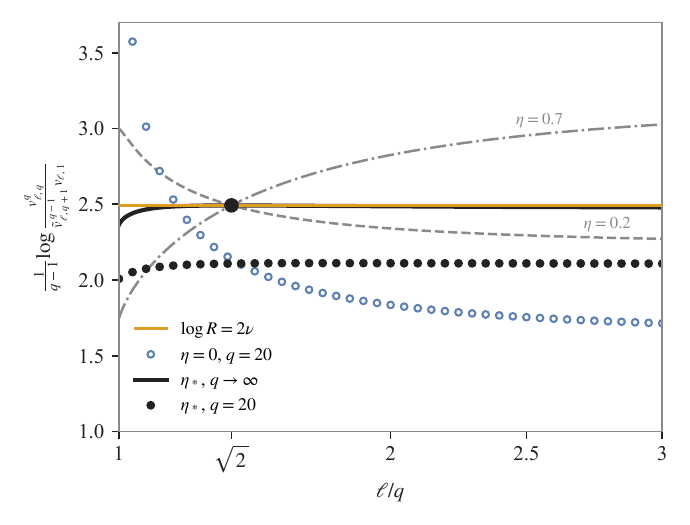}
\caption{\eq{eq:precD} as a ratio $\leq \log R$, on a single state of spin~$\ell$, {without null constraint  ($\eta=0$, open dots), and for the optimal $\eta=\eta_*$ (black)}, for which the $q\to\infty$ curve
has zero slope at $x=\sqrt2$ (lines: $q\to\infty$;
dots: $q=20$). 
$R=e^{2\nu}$ (orange) provides the stronger inequality:
the $\eta=\eta_*$  reaches it  at
$x=\sqrt2$.}
\label{fig:D}
\end{figure}

\vspace{5mm}
\emph{Upper and lower bound.} We can now combine Eqs.~\eqref{eq:uppers} and \eqref{eq:precD} to obtain a bound on the mass $\mu_q$ at which states with spin $q$ can appear. First we apply \eq{eq:precD} $q$ times, substituting $a_{2q+1,q+1}$ from the RHS back into the LHS at each time. The result is best expressed by writing $a_{2q+1,q+1}=a_{0,0}\,e^{-q\gamma_q}$ so that \eq{eq:precD}  becomes,
\[
 \gamma_{q}\le\gamma_{q-1}+\frac{\log R}{q}+\frac{\kappa}{q(q-1)},\qquad
 \kappa=\log\frac{a_{1,1}}{a_{0,0}} .
\]
Reiterated in $q$ gives 
{
\begin{align}
\gamma_q&\le\gamma_1+\sum_{p=2}^{q}\Big[\frac{\log R}{p}+\frac{\kappa}{p(p-1)}\Big]\nonumber\\
&\le\log R\,\log q+\log\frac{a_{1,1}}{a_{3,2}}-\frac{\kappa}{q},
\end{align}
with $\gamma_1\equiv\log(a_{0,0}/a_{3,2})$.
Equivalently, $
 a_{2q+1,q+1}\ge a_{1,1}\left({e^{\nu}}/{C\,q^{\nu}}\right)^{2q},$ with $
 C= e^{\nu}\sqrt{{a_{1,1}}/{a_{3,2}}}$
 and $2\nu=\log R$.
Inserting this in~\eq{eq:uppers}, 
$
 { \mu_q^{2q}\le\big(C\,q^{\nu}\big)^{2q},}
$
leading, as advertised, to \eq{eq:megabound202}. 

We can also rephrase this as a bound on the coupling of the spin-1 state, as in Eqs.~(\ref{eq:old-vector}) and (\ref{eq:finite-vector}). Crossing $a_{3,2}=a_{3,1}$ and $a_{1,1}=a_{1,0}$, together with
\eq{eq:threshold-bounds}, give $a_{3,2}\ge2\bar\lambda_1a_{0,0}/\mu_1^3$ and
$a_{1,1}\le a_{0,0}/\mu_0$, so that for $J\ge1$,
\begin{equation}
 \bar\lambda    _1\le\frac12\,\frac{\mu_1^3}{\mu_0\,\mu_J^2}\,(eJ)^{2\nu}\,.
\label{eq:coupling-bound}
\end{equation}As $J\to\infty$, this goes to zero for trajectories that do not respect the asymptotic bound, but it also provides non-trivial information at any finite $J$, see section~\ref{sec:coupling}.
\vspace{5mm}

The exponent $\nu$ is quite odd: where does it come from? We do not have an intuitive explanation. However, technically, had the
$v_{\ell,q}$ been simply of  the form {$[\ell(\ell+1)]^q/(q!)^2$}, as in their upper bound \eq{eq:fixbond}, then~{\eq{eq:minmax}} would give $\log R=2$ at large $q$, for
every state, and we would have found $m_J^2\le C\,J$, a linear trajectory in \emph{mass-squared}. From this point of view, it is the  specific form of the $v_{\ell,q}$, their zeroes as polynomials in $\ell$, and their departure from the dot-dashed lines in Fig.~\ref{fig:v} that leads to this specific exponent.

\section{Bounds on Couplings}
\label{sec:coupling}
{
While we state \eq{eq:concavity} as a direct bound  on the allowed range of masses for states on the leading trajectory, it can also be interpreted as a bound on the coupling~$\lambda_J$, requiring $\lambda_J = 0$ for $m_J < m_{J-1}$ or $m_J < 2m_{J-1}-m_{J-2}$. For $m_J$ anywhere within these boundaries, there is a limited range of $\lambda_J$-values allowed by positivity \cite{Albert:2024yap,Huang:2025icl}. The goal of this section is to understand this analytically.

Our result in 
\eq{eq:finite-vector}, taken at finite number of subtractions, can already be interpreted in this way. 
Yet, we have not been directly  targeting  couplings in its derivation, and it is easy to see that it is far from optimal. 
For example, in \eq{eq:threshold-bounds} we bounded $a_{n,0}$ as if all of $a_{0,0}$ came from states at $\mu_0$, but a fraction $\bar\lambda_1$ of it comes from the spin-1 pole at $\mu_1$. Keeping track of this  implies a more stringent version of the upper bounds in \eq{eq:threshold-bounds},
\begin{align}
 a_{n,0}&\le a_{0,0}\left[\frac{1-\bar\lambda_1}{\mu_0^n}+\frac{\bar\lambda_1}{\mu_1^n}\right]= A_n\frac{a_{0,0}}{\mu_0^n}\,,\nonumber\\
 a_{n,2}&\le A_2 \frac{a_{0,0}}{\mu_0^2\mu_2^{n-2}}\,,
 \label{eq:w1trick}
\end{align}
with $A_n\equiv1-\bar\lambda_1\left(1-(\mu_0/\mu_1)^n\right)$, which is smaller than one and decreasing with $\bar\lambda_1$.
{Using this  in Eq.~(\ref{eq:shift}) we find,
\begin{align}
\frac{2\bar\lambda_1}{\mu_1^{k}}&\le\frac{\eta\,A_2}{\mu_0^{2}\mu_2^{k-2}}+K_\eta\sqrt{\frac{A_{k-h}\,A_2}{\mu_0^{k-h+2}\mu_2^{k+h-2}}}\,.\label{eq:w1anyk}
\end{align}
So  now  the RHS decreases with $\bar\lambda_1$ instead of being independent of it, while the LHS increases, leading to a more stringent bound on the coupling.}  
We show this result in Fig.~\ref{fig:coupling}, where we fix $\mu_1 = 2\mu_0$  and plot the upper bound on $\bar{\lambda}_1$ as we vary $\mu_2$. We then compare \eq{eq:w1anyk}
for  increasing $k$  (green lines): as $k\to\infty$ a vertical wall develops at the location of the spectrum bound, forcing  $\bar{\lambda}_1 =0$ for $\mu_2/\mu_0 > (2\sqrt{2}-1)^2\sim3.34$.

In the figure, we also compare with a simple numerical maximization with the methods of \cite{Caron-Huot:2020cmc,Albert:2022oes,Berman:2023jys}, red-dotted line,  detailed in Appendix~\ref{app:numerics}. We observe that the mass bounds from $k\to\infty$ are completely out of reach of the numerical analysis, which has large tails also in the analytically forbidden region (right of vertical dashed line). Yet, at any $k$, the analytic  bounds -- which are based on a single null constraint -- are not competitive with the numerical analysis based on a combination of many finite-$k$ null constraints.
Moreover, at $\mu_2\to\mu_1$, the ``infinite spin tower'' amplitude $1/[(\mu_2-s)(\mu_2-t)]$ \cite{Caron-Huot:2020cmc} satisfies all the assumptions we impose and has $\bar\lambda_1 = 9\log2-6\simeq0.238$ (a star in Fig.~\ref{fig:coupling}). It is plausible that this amplitude saturates the bound; if it does it would be the optimal bound.

To obtain  optimal analytic bounds we would need to include all finite-$k$ null constraints in the \emph{analytic} results. While this is in general not possible, there is in fact a specific combination of the null constraints which can be resummed:
\begin{align}
 0&=\sum_{q\ge0}(-T)^q\big(a_{k+q,q}-a_{k+q,k}\big)\label{eq:NCsum}  \\&=\av{\frac{P_\ell(1-2T/\mu)}{\mu^{k+1}}-\frac{v_{\ell,k}}{\mu^{k}(\mu+T)}}\equiv\av{\frac{F_T(\ell,\mu)}{\mu^{k+1}}}\,,
\nonumber
\end{align}
where we have used that $\sum_q(-T)^qv_{\ell,q}/\mu^q=P_\ell(1-2T/\mu)$ and $\sum_q(-T)^q/\mu^q=\mu/(\mu+T)$, for $0\leq T< \mu_0$. This can be resummed because \eq{eq:NCsum} is simply the
coefficient of $s^k$ in $A(s,-T)=A(-T,s)$ (which is the very definition of crossing symmetry), written using \eq{eq:unsubtracted-dispersion}. This provides a different representation of null constraints -- already pointed out in \cite{Caron-Huot:2021rmr} -- which has the potential of being more efficient in accessing certain information.\footnote{The linear problem that leads to the optimal bound is associated to a functional (built of null constraints) that vanishes at values $\ell,\mu$ associated to an extremal spectrum. String-like spectra, or spectra from accumulation point amplitudes~\cite{Caron-Huot:2020cmc}, have infinitely many spins. Ordinary null constraints are polynomial in $\ell$, so that finitely many of them can never vanish on such a spectrum; instead the  null constraints \eq{eq:NCsum} oscillate in $\ell$ and have a chance of reaching these extremal theories more efficiently.}

{To see this in action, write \eq{eq:NCsum} for a meromorphic spectrum, $\sum_i\bar\lambda_iF_T(\ell_i,\mu_i)=0$, with $F_T=P_\ell(1-{2T}/{\mu})-{\mu}/({\mu+T})$ as defined in \eq{eq:NCsum}. Spin-0 and spin-1 contribute as,
\begin{equation}
    F_T(0,\mu)=\frac{T}{\mu+T}>0\,,\quad F_T(1,\mu)=-\frac{T\mu+2T^2}{\mu(\mu+T)}<0\,,
\end{equation}
while all other states have $F_T\le T/(\mu+T)$, since $|P_\ell|\le1$. 
Using the  trick of \eq{eq:w1trick} to bound all other couplings by $1-\bar\lambda_1$, we have,
\begin{equation}
 \bar\lambda_1\le\left[1+\frac{(\mu_0+T)(\mu_1+2T)}{\mu_1(\mu_1+T)}\right]^{-1},
 \label{eq:w1finitet}
\end{equation}
where we have thrown away the contribution of other spin-1 states at $\mu\geq \mu_1$, since they contribute negatively to the LHS. Since the right hand side shrinks with $T$, the optimal bound is obtained for the maximal allowed value of $T$. Naively, the resummation in \eq{eq:NCsum} applies only for $T < \mu_0$. However, since $P_0 = 1$ is $T$ independent and we are throwing out all spin-1 contributions except the one which contributes on the LHS, then we care only about the convergence of \eq{eq:NCsum} for spins $\geq 2$. Therefore, the resummation is possible for any $T\leq \mu_2$, where all $\ell\geq 2$ have $|P_\ell(1-2T/\mu)|\leq1$. Therefore we can take,
\begin{equation}
   0\leq T\leq \mu_2\,,
\end{equation}
leading to the orange line in Fig.~\ref{fig:coupling}.  \eq{eq:w1finitet} lies already extremely close to the numerical boundary.\footnote{Interestingly, using \eq{eq:NCsum} in the $T<0$ region can be shown to lead to our linear mass bound \eq{eq:concavity}, see~\cite{Huang:new}.}

We have been able to further improve on the bound numerically by ``smearing'' the constraint in $T$,  integrating the sum rule against a functional of $T$, effectively imposing the constraint at many values of $T$ at the same time. By optimizing the smearing functional, we obtain the orange dashed line in Fig.~\ref{fig:coupling} (as opposed to the red dashed, obtained with traditional methods) -- see details in Appendix \ref{app:numerics}. This bound achieves the optimal possible value as $\mu_2\to\mu_1$.  On the other hand, it does not appear to contain further special features, such as a preference for a linear mass-squared spectrum (as in string-theory, diamond in the figure), which would have manifested itself as a dip in the maximum coupling close to $\mu_2=3\mu_0$.

}
\begin{figure}[t]
\centering
\includegraphics[width=\linewidth]{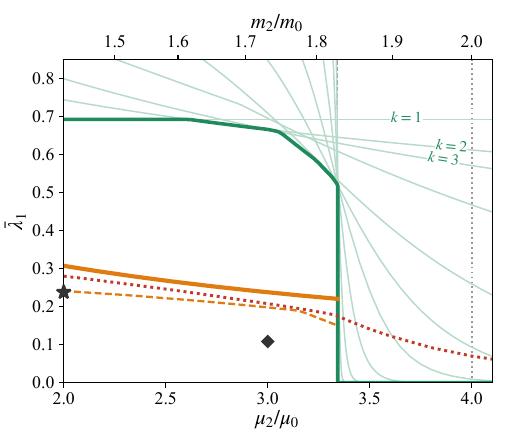}
\caption{Upper bounds on $\bar\lambda_1$ as a function of $\mu_2$, for $\mu_1=2\mu_0$. Comparison of \eq{eq:w1anyk}, with the best $h$ and $\eta$, for $k=1,2,3,\cdots,\infty$ (green)  and \eq{eq:w1finitet} with $T=\mu_2$ (orange solid).  Numerical bounds using null constraints \eq{eq:crossing} up to $k=10$ are red-dotted,  using  \eq{eq:NCsum} are orange-dashed, see Appendix \ref{app:numerics} for details. The amplitude $1/((\mu_2-s)(\mu_2-t))$ at $\mu_2=\mu_1$ and $\bar\lambda_0=0$ sits at the star, while string-like amplitude $\sum_{n\ge0}(\frac32+t)_n/[(\frac52)_n(1+n-s)]$, in units of $\mu_0$, with linear trajectory $\mu_n=(1+n)\mu_0$ at the diamond. Also shown are the mass bound \eq{eq:linearbndm2} (dashed gray) and the one from~\cite{Berman:2024kdh} (dotted).}
\label{fig:coupling}
\end{figure}

\section{Conclusions}
We have dramatically improved the analytic bounds on the spectrum of amplitudes poles, consistent with unitarity, causality and crossing symmetry, independently of couplings.
In the asymptotic limit of infinitely many subtractions along \eq{eq:finqlim}, dispersion relations imply that any finite number of spins can at most  lie on a linear spin-mass trajectory \eq{eq:concavity}. 
We illustrate this in Fig.~\ref{fig:spectrumfinal} for the lightest four masses, where we compare it with previous results~\cite{Berman:2024kdh}.
\begin{figure}[htbp]
\centering\includegraphics[width=\linewidth]{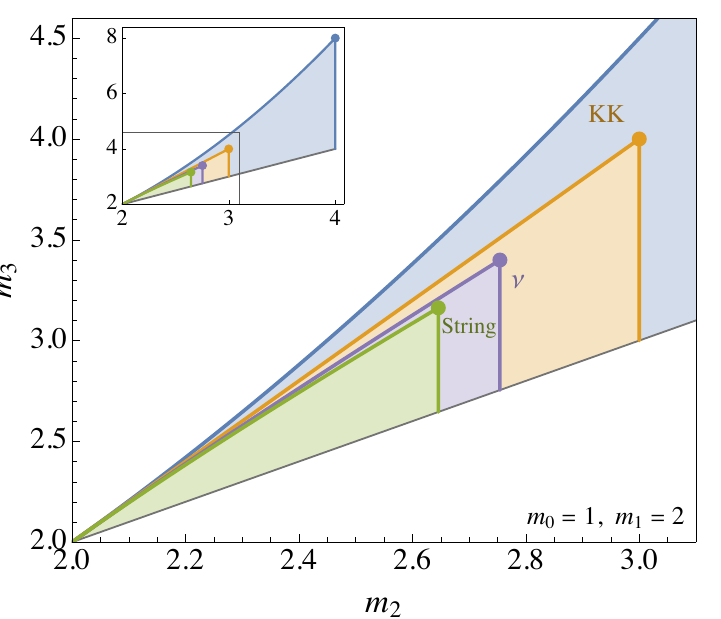}
 \caption{{The first four masses, for $m_0=1$ and $m_1=2$.
 Blue: geometric-mean bound of~\cite{Berman:2024kdh}, saturated by $m_J=2^J$.
 Orange:  linear bound~\eq{eq:concavity},
 saturated by $m_J=1+J$ (denoted KK).
 Purple: the asymptotic bound~\eq{eq:megabound202} extrapolated down to
 these states, saturated
 by $m_J=\big[1+(2^{2/\nu}-1)J\big]^{\nu/2}$. Green: the area spanned by superposing
 amplitudes with linear mass-squared trajectories as in string theory, saturated by  $m_J=\sqrt{1+3J}$~(string).}}
 \label{fig:spectrumfinal}
\end{figure}

The bound cannot be saturated at all spins: as we show in section~\ref{sec:trajectory} -- and already shown in Refs.~\cite{Eckner:2024pqt,Caron-Huot:2016icg} under different assumptions -- $m_J/J\to 0$ as $J\to\infty$. In fact, 
our asymptotic bound \eq{eq:asb} is much stronger than this, and implies that at large $J$ trajectories must be \emph{almost} linear in \emph{mass squared}, as it is the case in string theory. This asymptotic bound, extrapolated down to the lower masses for illustration, is also shown in 
Fig.~\ref{fig:spectrumfinal}, compared with the string spectrum. All our results are independent of the existence of subleading trajectories.

It is unclear whether these bounds are optimal. We do not have a consistent theory that saturates them and we have neglected many (positive) contributions to arrive to these simple inequalities in terms of a handful of essential quantities. We have carried out intense numerical analyses to find evidence for their violation, but they suffer from the slow convergence mentioned in the introduction. Yet, it is plausible that stronger bounds do exist, especially asymptotically in $J$, where it has long been expected that trajectories must be asymptotically linear \cite{Mandelstam:1974fq,Caron-Huot:2016icg}. 

However, it is also important to note that even if there exists a function which does saturate either of the bounds, this does not guarantee that there exists a physical theory with that function as its four-point amplitude. A full theory must also have consistently factorizing $n$-point amplitudes, which is not guaranteed by positivity at four-point. Therefore, achieving the broader goal of mapping out all possible UV complete theories with consistent tree-level amplitudes requires understanding more fully the constraints on S-matrices. Some progress has been made in this direction, but, outside of certain special cases \cite{Berman:2025owb,Elvang:2026pmc,Cheung:2026lpv,Berman:2026ezk}, the known extension of positivity to $n$-point allows any consistent four-point amplitude by tuning the higher point amplitudes \cite{Cheung:2025nhw}.\footnote{For example, with just the constraints of \cite{Cheung:2025nhw}, any four point amplitude is compatible once we simply set $A_{n} =0$ for $n > 4$.}

It's also clear that our analytic understanding of the coupling bounds is lacking. It has been suggested that couplings should be maximized by linear trajectories \cite{Berman:2024wyt,Huang:2025icl} and that a corner in the coupling bounds could correspond to the amplitude of large-$N$ QCD \cite{Albert:2023seb}. Having an analytic understanding of either of these statements could be quite dramatic: the former a step towards a genuine realization of the old $S$-matrix bootstrap philosophy of finding the ``most strongly coupled'' theory, and the latter potentially giving a novel understanding of the amplitude of large-$N$ QCD. 

\begin{table*}[th]
\centering
\small
\setlength{\tabcolsep}{6pt}
\setlength{\aboverulesep}{0pt}
\setlength{\belowrulesep}{0pt}
\renewcommand{\arraystretch}{1.3}
\begin{tabular}{@{}lc ccc|ccc@{}}
\toprule
 & & \multicolumn{3}{c|}{QCD (MeV)} & \multicolumn{3}{c}{Superstring (units of $1/\sqrt{\alpha'}$)}\\
\cmidrule(lr){3-5}\cmidrule(l){6-8}
State & $J$
 & $m_{J-1}^2/m_{J-2}$
 & $2m_{J-1}-m_{J-2}$
 & Measured~\cite{ParticleDataGroup:2024cfk}
 & $m_{J-1}^2/m_{J-2}$ & $2m_{J-1}-m_{J-2}$ & $m_J$\\
\midrule
$\rho(770)$    & 1 & --   & --   & $775.3\pm0.2$ & --    & --    & 1.414 \\
$f_2(1270)$    & 2 & --   & --   & $1275\pm1$    & 2.000 & 1.828 & 1.732 \\
$\rho_3(1690)$ & 3 & 2098 & 1776 & $1689\pm2$    & 2.121 & 2.050 & 2.000 \\
$f_4(2050)$    & 4 & 2237 & 2103 & $2018\pm11$   & 2.309 & 2.268 & 2.236 \\
$\rho_5(2350)$ & 5 & 2411 & 2347 & $2330\pm35$   & 2.500 & 2.472 & 2.449 \\
$f_6(2510)$    & 6 & 2690 & 2642 & $2470\pm50$   & 2.683 & 2.663 & 2.646 \\
$\rho_7$       & 7 & 2618 & 2610 & ?             & 2.858 & 2.842 & 2.828 \\
\bottomrule
\end{tabular}
\caption{Upper bounds on the masses of  states on the leading QCD Regge trajectory, compared with  measured values~\cite{ParticleDataGroup:2024cfk} (fifth column). The bounds are evaluated  on the central values of the two lighter states, ignoring experimental error; they use   1-subtracted dispersion relations.  Third column for the bound in \cite{Berman:2024kdh};  fourth column for the new bound \eq{eq:concavity}, which is always stronger. The last three columns show the same quantities for the superstring amplitude $\Gamma(-\alpha's)\Gamma(-\alpha't)/\Gamma(1-\alpha's-\alpha't)$, whose leading trajectory is $\alpha'm_J^2=J+1$ and  admits 0-subtracted dispersion relations.}
\label{tab:mesons}
\end{table*}

Finally, as in \cite{Berman:2024kdh}, it is intriguing to compare our results with the experimentally measured spectrum of QCD, motivated by the similarity between  large-$N$ and finite-$N$ QCD, at least on the leading trajectory \cite{Albert:2023seb,Cordoba:2026wsy}. 
We do this in Table \ref{tab:mesons}, and include the comparison with the linear Regge trajectory of the string amplitude for reference.  All measured masses lie within the analytic bounds we derive, but  the $\rho_5$ meson in particular very nearly saturates the upper limit, at 99.3\% of its analytic maximum.

\section*{Acknowledgments}
We are happy to thank B.~Bellazzini, Y.~Huang, L.~Lin, L.~Lindwasser, S.~Ricossa, F.~Sciotti for discussions. We also thank Y.~Huang, L.~Lindwasser, and J.~Tsai for sharing their work \cite{Huang:new} and coordinating submission. Assistance was provided by Claude Opus 5.5.
\appendix

\section{Consecutive spins and arbitrary subtractions}
\label{sec:subtractions}
The argument of section \ref{sec:vector} can be extended to arbitrary number of subtractions $N$, and any consecutive spins $J-1,J,J+1$.
We use $ a_{k,q}$ only for $k-q\ge N$ and consider poles of increasing spin at squared masses
$0<\mu_{J-1}<\mu_J<\mu_{J+1}$. Then one can  run the above arguments 
using~$q=k-J$ instead of $q=k-1$. %
With this replacement, and 
$0,1,2\to J-1,J,J+1$, \eqref{eq:shift} reads
$$a_{k,J}\le\eta\,a_{k,J+1}+K_\eta\sqrt{a_{k-h,J-1}a_{k+h,J+1}},$$
and we need $k\ge N+J+1$, $h\ge1$, $k-h\ge N+J-1$ and  $J\ge N+1$, so that every
coefficient before and after crossing is dispersive.

We now use $ a_{n,p}\le a_{N+p,p}\mu_p^{-(n-N-p)}$ for $n\ge N+p$ that follows from {\eq{eq:moment-ineqs2}} and the fact that the first expression in \eq{eq:threshold-bounds} receives the spin-$J$ pole contribution $a_{k,J}\ge\lambda_Jv_{J,J}\mu_J^{-k-1}$. Hence,
\begin{align}
 \lambda_Jv_{J,J}\mu_J^{-k-1}
 \le{}&\eta\, a_{N+J+1,J+1}\mu_{J+1}^{-(k-N-J-1)}\\
 &+K_\eta\sqrt{a_{N+J-1,J-1}a_{N+J+1,J+1}}\nonumber\\
 &\,\times\mu_{J-1}^{-(k-h-N-J+1)/2}
 \mu_{J+1}^{-(k+h-N-J-1)/2}.\nonumber
 \label{eq:generic-finite}
\end{align}
For fixed $N,J$,  $h=\lfloor\alpha k\rfloor$ and $\eta=k$, the limit
$k\to\infty$ is as in Sec.~\ref{sec:vector}, since $q$ and $k-1$ differ by a
constant. This gives the analog of \eq{eq:log-bound} with $\mu_0,\mu_1,\mu_2\to \mu_{J-1},\mu_J,\mu_{J+1}$,
leading to
\begin{equation}
 {m_{J-1}+m_{J+1}\le2m_J,\qquad J\ge N+1.}
 \label{eq:concavityapp}
\end{equation}
Thus a finite number of subtractions changes which low spins are
controlled, but not the resulting inequality above them.

\section{Numerics}
\label{app:numerics}
{
The red and orange dashed curves in Fig.~\ref{fig:coupling} are obtained from  maximising $\bar\lambda_1$ over all $\bar\lambda_i\ge0$, subject to  $\sum_i\bar\lambda_i=1$ and  $\sum_i\bar\lambda_iF_r(\ell_i,\mu_i)=0$, where  $F_r$ is a combination in $q,k$ of ${ v_{\ell_i,k-q}-v_{\ell_i,q}}/{\mu_i^{k+1}}$ for the red line and a combination in $T,k$ of $F_T$ for the orange line. This is a linear-programming problem, which we solve in Mathematica. Any $\Phi=\sum_rc_rF_r$ with $\Phi\ge-y$ on all allowed states and $\Phi(1,\mu_1)\ge1-y$ implies $\bar\lambda_1\le y$. We solve both programs in double precision on a grid of spins up to 3000 and masses-squared up to $10^5\mu_0$.

For the red curve $F_r$ is built with  30 null constraints $a_{k,q}=a_{k,k-q}$ with $k\le10$. As double check, at $\mu_2=2,3,4\,\mu_0$ we have also solved this program with  150  digits, scanning spins up to $10^8$ and the limit $\ell,\mu\to\infty$ at fixed $\ell^2/\mu$, and also proved $\Phi\ge-y$ for all masses and spins exactly, by expanding $\Phi$, a polynomial in $1/\mu$ and $\ell(\ell+1)$, in Bernstein polynomials. The results agreed. 

For the orange dashed curve $F_r$ is built out of the relations  \eq{eq:NCsum} for $k\le3$, integrated over $T=\mu_2(1-z)/2$ against $P_j(z)$ with $j\le7$. 
At $\mu_2=3\mu_0$ we double-checked the results using a different discretisation, with \eq{eq:NCsum} at nine values of $T$, all spins up to 6000 and masses up to $10^{18}\mu_0$: we found agreement to within $0.1\%$.
}

\bibliographystyle{apsrev4-1}
\bibliography{references}
\end{document}